\documentclass[12pt,a4paper,twoside]{article}
\usepackage[left=75.3pt,textwidth=470pt,top=79pt,textheight=648pt,
            headheight=13pt,headsep=18pt]{geometry}
\usepackage[OT1]{fontenc}

\usepackage{graphicx,amsmath,amssymb,mathtools,bm,booktabs}
\usepackage{tikz}
\usetikzlibrary{arrows.meta,positioning,fit,shapes.misc,shapes.geometric,calc}
\usepackage[edges]{forest}
\usepackage{placeins,caption}
\usepackage[round,authoryear]{natbib}
\usepackage[hidelinks]{hyperref}
\newcommand{\paperTitle}[1]{A Two-Stage Bayesian Adaptive Enrichment Design with Primary Endpoint#1%
Decisions Informed by Auxiliary Endpoints}
\newcommand{\runningTitle}{Adaptive Enrichment with Auxiliary Endpoints}
\hypersetup{
  pdftitle={\paperTitle{ }},
  pdfauthor={Jiayin Chen, Shirin Golchi, Erica E. M. Moodie, Zoe Moodie},
  pdfkeywords={Adaptive enrichment design; Auxiliary endpoints; Bayesian additive regression trees; Subgroup detection.}
}

\makeatletter
\def\ps@paper{%
  \def\@oddhead{\fontsize{9}{11}\selectfont
    \hfil\textit{\runningTitle}\hfil\llap{\thepage}}%
  \def\@evenhead{\fontsize{9}{11}\selectfont\thepage\hfil}%
  \let\@oddfoot\@empty\let\@evenfoot\@empty}
\renewcommand{\@seccntformat}[1]{\csname format@#1\endcsname}
\def\format@section{\thesection.\enspace}
\def\format@subsection{\textnormal{\thesubsection}\enspace}
\renewcommand{\section}{\@startsection{section}{1}{0pt}%
  {-20pt plus -3pt minus -3pt}{2pt}{\normalfont\bfseries}}
\renewcommand{\subsection}{\@startsection{subsection}{2}{0pt}%
  {-10pt plus -2pt minus -2pt}{2pt}{\normalfont\itshape}}
\makeatother
\definecolor{myblue}{RGB}{0,96,192}
\forestset{
  my tree/.style={
    for tree={
      draw=myblue!70,
      edge=myblue,
      grow'=south,
      s sep=8mm,
      l sep=6mm,
      minimum size=3pt,
      inner sep=1.2pt,
      circle,
    },
    where n children=0{
      draw=none,
      circle,
      inner sep=1pt,
    }{},
  },
}

\begin{document}
\setlength{\evensidemargin}{\oddsidemargin}
\pagenumbering{roman}
\thispagestyle{empty}
\begingroup
\setlength{\parindent}{0pt}
\vspace*{23pt}
{\centering
{\fontsize{12}{25.2}\selectfont\bfseries\paperTitle{\\}\par}
\vskip 26pt
{\fontsize{10}{21.6}\selectfont
\textbf{Jiayin Chen$^{1,*}$, Shirin Golchi$^1$, Erica E. M. Moodie$^1$ and Zoe Moodie$^2$}\\[3pt]
$^1$Department of Epidemiology, Biostatistics, and Occupational Health,\\
McGill University, Montr\'eal, QC, Canada\\
$^2$Vaccine and Infectious Disease Division,\\
Fred Hutchinson Cancer Center, Seattle, WA, USA\\
$^{*}$\textit{email:} \href{mailto:jiayin.chen2@mail.mcgill.ca}{jiayin.chen2@mail.mcgill.ca}\par}}
\vskip 40pt
{\fontsize{9}{18}\selectfont
\textsc{Summary:}\quad Clinical trials increasingly measure multiple endpoints to capture meaningful dimensions of treatment response. Motivated by the HVTN 503/Phambili vaccine trial, which assessed both HIV acquisition and vaccine-induced T-cell response, we propose a nonparametric Bayesian adaptive framework that uses multiple endpoints to estimate individualized treatment benefit and harm with respect to the primary endpoint. The joint endpoint profile is modeled as a multinomial response using multinomial Bayesian additive regression trees (mBART), which incorporates auxiliary endpoint information to improve estimation of the primary treatment effect. Posterior treatment-effect distributions quantify evidence of clinically meaningful benefit or harm and identify sensitive subgroups. At the first stage interim analysis, profiles with strong posterior evidence of treatment harm are excluded from subsequent recruitment; results from subsequent analyses are used to adaptively enrich enrollment to the treatment-sensitive subgroup and inform efficacy or futility stopping decisions.  Under the global null scenarios, the calibrated design achieves empirical type I error rates close to the nominal level. These rates are slightly higher when treatment benefit is restricted to 5\% of the initial population. Under alternative scenarios, mBART generally improves power and subgroup detection relative to the design that accounted for primary outcome alone using BART, with the largest gains under nonlinear treatment-effect heterogeneity. The applicability of the proposed approach is demonstrated in a simulation study informed by the HVTN 503/Phambili and HVTN 502/Step trials.\par
\vskip -3pt
\resizebox{\linewidth}{!}{\textsc{Key words:}\quad Adaptive enrichment design; Auxiliary endpoints; Bayesian additive regression trees; Subgroup detection.}\par}
\endgroup
\clearpage

\pagenumbering{arabic}
\pagestyle{paper}
\fontsize{12}{26.1}\selectfont
\section{Introduction}

Randomized trials often report treatment effects at the population level, which may mask clinically meaningful benefit or harm in particular subgroups \citep{kent2010assessing,gabler2009dealing}. For example, neither the HVTN 502/Step trial nor the HVTN 503/Phambili trial demonstrated efficacy of the MRKAd5 vaccine in preventing HIV-1 acquisition \citep{buchbinder2008efficacy,gray2011safety}. Subsequent follow-up analyses indicated increased HIV-1 acquisition among vaccinated men in both trials \citep{duerr2012extended,moodie2015continued}. In particular, an elevated risk was observed during the first 18 months of follow-up in adenovirus serotype 5 (Ad5) seropositive or uncircumcised men in the HVTN 502/Step  trial.

Identifying subgroups experiencing differential treatment benefit or harm is statistically challenging as treatment-by-covariate interaction effects are often difficult to detect in trials designed primarily to estimate overall treatment effects \citep{brookes2004subgroup}. Clinical trials often assess additional endpoints such as co-primary, secondary, and exploratory biomarker endpoints for clinical, biological, or regulatory reasons \citep{guidance2017multiple}. These additional endpoints may provide information relevant to learning treatment-response patterns. Multiple outcomes may be incorporated into the analysis and decision-making in various ways. A central distinction is whether additional outcomes contribute to defining the decision target or inform estimation of treatment effects on a prespecified primary endpoint. In the former setting, utility-based approaches combine outcomes into a composite score reflecting their relative importance \citep{luckett2021estimation,butler2018incorporating}; benefit--risk formulations optimize benefit subject to a constraint on average risk \citep{wang2018learning}; and set-valued regimes recommend all treatments associated with noninferior outcome profiles \citep{laber2014set}. In the latter setting, additional endpoints may provide information about variation in the primary treatment effect across individuals.  We refer to these as \textit{auxiliary endpoints}. For example, \citet{wu2024bayesian} proposed a Bayesian multivariate hierarchical model (BHM) that borrows information across auxiliary outcomes and defines a treatment benefit index for the primary outcome. These various approaches provide tools for leveraging multiple outcomes to inform individualized treatment rules from completed trial data, but they do not specify interim enrollment or stopping decisions.

In addition to incorporating auxiliary endpoints at the analysis stage, treatment effect heterogeneity can also be addressed at the design stage. Adaptive enrichment designs (AED) use accumulating trial data to guide prespecified interim decisions, including whether to continue enrollment in the overall population, restrict subsequent enrollment to a promising subgroup, or stop early for efficacy or futility \citep{wang2009adaptive}. \citet{simon2013adaptive} demonstrated that adaptive enrichment could improve power while maintaining type I error control in their evaluated settings. Adaptive enrichment can also address safety concerns. \citet{rosenblum2016multiple} noted that enrollment in a subgroup should be discontinued when there is sufficient evidence of treatment-related harm, even while trial recruitment for other subgroups continues. Within adaptive enrichment design, incorporating additional outcomes can also contribute to subgroup learning or to the criteria used for trial decisions in different ways.  \citet{park2022bayesian} used an early response to assist subgroup learning and enrichment for a primary survival endpoint. \citet{qian2017sensitivity} used an earlier continuous measurement to improve estimation of the treatment effect on a later continuous primary outcome. \citet{sinha2019adaptive} developed an adaptive enrichment design with binary co-primary endpoints and prespecified subgroups, which requires evidence of efficacy on both endpoints. An open question is how to use auxiliary endpoints to guide exclusion for harm and enrichment for benefit when both decisions concern the same primary endpoint. This is challenging when the form of treatment effect heterogeneity is unknown.

In this paper, we integrate joint outcome modeling with a two-stage Bayesian adaptive enrichment design. We focus on discrete primary and auxiliary endpoints, using the latter to improve estimation of the treatment effect on the former. We propose flexibly modeling the joint endpoint profile as a multinomial response in a multinomial Bayesian additive regression trees model and using the posterior evidence to guide a two-stage adaptive design where in the first stage covariate profiles with evidence of harm are excluded, and enrollment is restricted to profiles with evidence of benefit in the second stage.

The remainder of this manuscript is organized as follows. Section~\ref{chap:METHODS} defines the joint model, estimands, and two-stage adaptive enrichment design. Section~\ref{chap:simulation} compares the proposed approach to existing methods in a set of simulated scenarios with respect to subgroup detection and trial operating characteristics. Section~\ref{chap:application} presents an HVTN 503/Phambili and HVTN 502/Step informed synthetic HIV vaccine scenario with a focus on exclusion due to harm and subsequent enrichment.  Section~\ref{chap:discussion} discusses the main findings, limitations, and future research extensions.

\section{Methods}
\label{chap:METHODS}
We aim to develop a Bayesian enrichment trial design that can efficiently identify subgroups of participants with evidence of benefit from the proposed treatment while excluding subgroups of individuals who may experience harm. Our proposed approach is to model the joint endpoint profile as a multinomial response using multinomial Bayesian additive regression trees (mBART) \citep{sparapani2021nonparametric}. This section first describes the mBART model for discrete endpoints and defines the estimands used to characterize individualized treatment benefit and harm. We then describe the adaptive enrichment design with its decision criteria.

\subsection{Analysis model and estimands}
\label{sec:analysis_model}
We consider a randomized trial with a primary endpoint \(Y\) and an auxiliary endpoint \(Z\), having \(J_Y\) and \(J_Z\) categories, respectively. For participant \(i=1,\ldots,n\), let \(t_i\in\{0,1\}\) denote randomized treatment assignment, where \(t_i=1\) denotes treatment and \(t_i=0\) denotes control, and let \(\boldsymbol x_i\in\mathcal{X}\) denote the baseline covariates. Throughout, uppercase and lowercase letters denote random variables and their realizations, respectively, and bold symbols denote vectors.  We define the joint categorical endpoint $C_i=\nu(\,Y_i,Z_i\,)\in\{1,\ldots,J\},\;J=J_YJ_Z$, where \(\nu(\cdot)\) is a one-to-one mapping from the joint outcome space to \(\{1,\ldots,J\}\). For example, with binary endpoints, we specify $\nu(0,1)=1,\;\nu(0,0)=2,\; \nu(1,1)=3,\; \nu(1,0)=4.$ In the motivating HIV vaccine application, \(Y\) indicates whether HIV infection occurred (1 = yes, 0 = no), and \(Z\) indicates whether a positive T-cell response was observed (1 = yes, 0 = no). The categories are ordered to give priority to the primary endpoint, with the auxiliary endpoint used to distinguish outcomes having the same primary endpoint value. We model the conditional distribution of the joint outcome using mBART. For \(j=1,\ldots,J-1\), define
\[
q_j(t,\boldsymbol x;\boldsymbol{\Theta})=\Pr\{C_i=j\mid C_i\notin \{1,\ldots,j-1\},
t,\boldsymbol x;\boldsymbol{\Theta}\}\
=\Phi\{\mu_j+\sum_{r=1}^{R_{\mathrm{tree}}}
g_r^{(j)}(t,\boldsymbol x;\boldsymbol{\Theta_j})\}.
\]
Here, \(\Phi(\cdot)\) is the standard normal cumulative distribution function, \(\mu_j\) is a centering offset, and \(g_r^{(j)}(\cdot;\boldsymbol{\Theta_j})\) is the \(r\)th regression-tree function for component \(j\). The parameter vector \(\boldsymbol{\Theta_j}\) contains the tree structures and terminal-node parameters for component \(j\) and we write $\boldsymbol{\Theta}=(\bm \Theta_1,\ldots,\bm \Theta_{J-1}).$  This Bayesian nonparametric model accommodates nonlinear covariate effects and treatment-by-covariate interactions without requiring a parametric regression function \citep{sparapani2021nonparametric}. Under the category ordering induced by \(\nu\), the model represents the \(J\)-category distribution through \(J-1\) sequential binary probit BART models. Thus, \(q_1\) models the first category directly, whereas, for \(j\ge2\),  \(q_j\) is conditional on the outcome not belonging to preceding categories.  Further summarizing the notation \(q_j=q_j(t,\boldsymbol x;\Theta_j)\), the joint category probabilities can be expressed as follows:
\[
\pi_1=q_1,\qquad
\pi_j=q_j\prod_{k<j}(1-q_k),\quad j=2,\ldots,J-1,
\qquad
\pi_J=\prod_{k<J}(1-q_k).
\]
These probabilities define \(\Pr(C_i=j\mid t,\bm x;\boldsymbol{\Theta}) =\pi_j(t,\bm x;\boldsymbol{\Theta})\) and satisfy \(\sum_{j=1}^J\pi_j(t,\boldsymbol x;\boldsymbol{\Theta})=1\). We fit joint category probabilities using the \texttt{mbart} function in the \texttt{BART} R package. The tree priors and posterior computation settings are described in Web Appendix A.

Let $\mathcal{O}_n=\{(c_i,t_i,\bm x_i):i=1,\ldots,n\}$ denote the observed analysis data. Assuming conditional independence across participants, the posterior distribution under the multinomial likelihood for the joint endpoint categories and the mBART prior $p(\bm \Theta)$ is
\begin{equation*}
  p(\boldsymbol{\Theta}\mid\mathcal{O}_n)
  \propto
  p(\boldsymbol{\Theta})
  \prod_{i=1}^n\prod_{j=1}^J
  \{\pi_j(t_i,\bm x_i;\boldsymbol{\Theta})\}^{\mathbf{1}(c_i=j)}.
  \label{eq:posterior}
\end{equation*}
While the model is fitted to the joint endpoint, the clinical estimands are defined on the primary endpoint \(Y\). Let \(\mathcal Z\) denote the support of \(Z\), and define the set of joint endpoint categories corresponding to the primary outcome \(Y=y\) as $\mathcal J_y = \{\nu(y,z):z\in\mathcal Z\}.$ For a given \(\boldsymbol{\Theta}\) and any primary outcome value \(y\), the conditional probabilities for the primary outcome under treatment \(t\) for participants with covariate profile \(\bm x\) are obtained by marginalizing over the corresponding joint endpoint categories:
\begin{equation}
p_t(y\mid \bm x;\boldsymbol{\Theta})=
\sum_{j\in\mathcal J_y}\pi_j(t,\bm x;\boldsymbol{\Theta})=
\Pr(Y_i=y\mid t,\bm x;\boldsymbol{\Theta}),\qquad t\in\{0,1\}.
\label{eq:pt_primary}
\end{equation}
The auxiliary endpoint is incorporated through the joint outcome. The joint category probabilities are constructed from the conditional binary probit models for \(q_j(t,\bm{x};\bm \Theta_j)\) defined above. Summing the joint-category probabilities corresponding to \(Y=y\) yields the primary-endpoint probability in Equation \eqref{eq:pt_primary}. The trial decision concerns whether treatment  \(T=1\) increases the probability of the favorable primary outcome relative to control  \(T=0\). Let \(y^*\) denote the prespecified favorable outcome value. We define the \textit{individualized treatment effect} (ITE) as the risk difference: $\operatorname{ITE}(\bm x;\boldsymbol{\Theta})= p_1(y^*\mid \bm x;\boldsymbol{\Theta})-p_0(y^*\mid\bm x;\boldsymbol{\Theta}).$ Here, ITE represents the average treatment effect on the probability of the favorable primary outcome for participants with covariate profile $\bm x$. When the model correctly represents the true treatment effect, for a prespecified margin $\Delta_{\mathrm{ind}}\ge0$ based on clinical judgment, the true \textit{treatment-sensitive} and \textit{treatment-harmed} subgroups are respectively defined as
\[
\mathcal S = \{\bm x\in\mathcal X:
  \mathrm{ITE}(\bm x; \bm \Theta)> \Delta_{\mathrm{ind}}\},\qquad
\mathcal H = \{\bm x\in\mathcal X:
  \mathrm{ITE}(\bm x; \bm \Theta)< -\Delta_{\mathrm{ind}}\}.
\]
Let \(F_X\) denote the distribution of baseline covariates in the initially eligible population. We respectively define the prevalence of the treatment sensitive subgroup $\rho$ and the proportion of individuals outside the treatment harmed subgroup $\varrho$ as
\[\rho=\Pr(\bm X\in \mathcal  S)=\int_{\mathcal{X}} \mathbf 1\{\bm x\in \mathcal  S\}\,dF_X(\bm x),\qquad \varrho=\Pr(\bm X\notin \mathcal  H)
=\int_{\mathcal X}\mathbf 1\{\bm x\notin \mathcal  H\}\,dF_{\bm X}(\bm x).\]
When \(\rho>0\), the average treatment effect (ATE) in the sensitive subgroup is
\[\operatorname{ATE}_{\mathcal S} = E_{F_{\bm X}}\!\left[ \operatorname{ITE}(\bm X;\bm \Theta) \mid \bm X\in \mathcal S \right].\]
The trial aims to identify a subgroup of sufficient prevalence for which treatment provides a clinically meaningful benefit on the primary endpoint. Let \(\rho_{\min}\in(0,1)\) denote the prespecified minimum prevalence of $\mathcal S$. When the model correctly represents the true treatment effect, the alternative hypothesis can be expressed as
\[
H_1:\quad \mathrm{ATE}_{\mathcal S}>\Delta_{\mathrm{trial},E}
\quad\text{for a proportion }\rho\;(\geq\rho_{\min})
\text{ of the initial population}.
\]
We take the null hypothesis to be the complement of $H_1$, i.e., $\rho <\rho_{\min}$ or $ \mathrm{ATE}_{\mathcal S}\leq \Delta_{\mathrm{trial},E}$. Since the true individualized treatment effects are unknown, membership in \(\mathcal S\) and \(\mathcal H\) must be inferred from the observed trial data. To characterize covariate profiles with posterior evidence of treatment benefit, we define the \textit{posterior benefit probability}:
\begin{equation}
\phi^{+}(\bm x)=\Pr\!\left\{\operatorname{ITE}(\bm x;\bm\Theta)>
\Delta_{\mathrm{ind}}\mid \mathcal{O}_n
\right\},
\label{eq:posterior-benefit-probability}
\end{equation}
which is estimated via Monte Carlo. The estimated \textit{treatment-sensitive subgroup} contains covariate profiles for which the posterior benefit probability is at least the prespecified threshold:
\begin{equation}
\widehat{\mathcal{S}}=
\left\{
\bm x\in\mathcal{X}:\widehat{\phi}^{+}(\bm x)\geq \eta
\right\},
\label{eq:estimated-benefit-subgroup}
\end{equation}
where the threshold \(\eta\) reflects the strength of evidence required to classify a covariate profile as treatment-sensitive. Holding the estimated posterior benefit probabilities fixed, increasing $\eta$ requires stronger posterior evidence of benefit for inclusion in the treatment-sensitive subgroup. In practice, $\eta$  is calibrated in simulation studies at the design stage to achieve desired operating characteristics. Similarly, the \textit{posterior harm probability} is defined as
\begin{equation}
\phi^{-}(\bm x)=
\Pr\!\left\{
\operatorname{ITE}(\bm x;\bm\Theta)<
-\Delta_{\mathrm{ind}}\mid\mathcal{O}_n
\right\},
\label{eq:posterior-harm-probability}
\end{equation}
and the estimated \textit{treatment-harmed subgroup} is obtained as
\begin{equation}
\widehat{\mathcal{H}}=
\left\{
\bm x\in\mathcal{X}:
\widehat{\phi}^{-}(\bm x)\geq \eta
\right\}.
\label{eq:estimated-harm-subgroup}
\end{equation}
For simplicity, we use the same margin $\Delta_{\mathrm{ind}}$ to define benefit and harm, although distinct clinical margins could be specified separately in general. Similarly, the posterior probability threshold, \(\eta\), which determines the strength of posterior evidence for conclusions, may differ for benefit and harm classification. However, additional decision parameters would add to the complexity of the design and the calibration process.

To estimate the average treatment effect in the true treatment-sensitive subgroup \(\mathrm{ATE}_{\mathcal S}\), we replace the unknown \(\mathcal S\) with its estimate \(\widehat{\mathcal S}\). To approximate population-level quantities under \(F_X\), we use a fixed reference sample of \(N_{\mathrm{ref}}\) baseline profiles, where \( \bm x_j^{\mathrm{ref}}\) denotes the \(j\)th baseline profile in the reference sample drawn from $F_X$. Provided that the reference sample contains at least one covariate profile in \(\widehat{\mathcal S}\), we compute the subgroup ATE for draw \(m\) holding \(\widehat{\mathcal S}\) fixed across posterior draws as
\begin{equation}
\widehat{\mathrm{ATE}}_{\widehat{\mathcal S}}^{(m)}=
\frac{
\displaystyle\sum_{j=1}^{N_{\mathrm{ref}}}
\mathbf 1\{\boldsymbol x_j^{\mathrm{ref}}\in\widehat{\mathcal S}\}
\mathrm{ITE}(\boldsymbol x_j^{\mathrm{ref}};\Theta^{(m)})
}{
\displaystyle\sum_{j=1}^{N_{\mathrm{ref}}}
\mathbf 1\{\boldsymbol x_j^{\mathrm{ref}}\in\widehat{\mathcal S}\}
}.
\label{eq:selected-subgroup-ate-estimator}
\end{equation}
The posterior mean subgroup ATE is estimated as $\widehat{\operatorname{ATE}}_{\widehat{\mathcal{S}}}=\frac{1}{M}\sum_{m=1}^{M} \widehat{\operatorname{ATE}}_{\widehat{\mathcal{S}}}^{(m)},$ with uncertainty summarized by a 95\% equal-tailed credible interval obtained from the empirical posterior quantiles.

\subsection{Two-stage Bayesian adaptive trial design and decision criteria}
\label{sec:adaptive-designs}

The analysis model and estimands in Section \ref{sec:analysis_model} were defined for a generic observed dataset \(\mathcal{O}_n\). We now describe how the analysis and decision criteria are incorporated into a two-stage Bayesian adaptive design. Consider a randomized clinical trial with maximum sample size \(n_K\) and \(K\) planned analyses.  Let \(n_k\) denote the cumulative number of enrolled and randomized participants whose primary and auxiliary outcomes are included in analysis \(k\), for \(k=1,\ldots,K\), where \(k<K\) are interim analyses and \(k=K\) is the final analysis. The model is fitted to \(\mathcal O_{n_k}\), yielding the posterior distribution \(p(\boldsymbol\Theta\mid\mathcal O_{n_k})\). Using posterior draws \(\bm \Theta_{n_k}^{(1)},\ldots,\bm \Theta_{n_k}^{(M)}\) from this distribution, we estimate the posterior benefit and harm probabilities in Equations \eqref{eq:posterior-benefit-probability} and \eqref{eq:posterior-harm-probability}. The corresponding subgroup classifications are determined by the threshold rules in Equations \eqref{eq:estimated-benefit-subgroup} and \eqref{eq:estimated-harm-subgroup}. At a given analysis, the events defining \(\widehat\phi_k^{+}(\boldsymbol x)\) and \(\widehat\phi_k^{-}(\boldsymbol x)\) are mutually exclusive, so $\widehat\phi_k^{+}(\boldsymbol x)+\widehat\phi_k^{-}(\boldsymbol x)\leq1.$ Therefore, when \(\eta>0.5\), a covariate profile cannot simultaneously be classified as treatment-sensitive and treatment-harmed. Operationally, the two classifications have sequential roles in the proposed design. The treatment-harmed subgroup identified at the first stage is used to define additional exclusion criteria. Later, recruitment will be restricted to treatment-sensitive subgroups to enable adaptive enrichment. Within each recruitment cohort, eligible participants are randomized with equal probability to treatment and control. With at least one reference profile belonging to the estimated subgroup, the subgroup ATE can be obtained from Equation~\eqref{eq:selected-subgroup-ate-estimator} for either the stage I treatment-harmed subgroup or a stage II treatment-sensitive subgroup.

Participants are initially enrolled and randomized from a general eligible population defined by \(\mathcal X\). At analysis \(k=1\), the posterior probability of harm is updated using \(\mathcal O_{n_1}\), and the treatment-harmed subgroup is estimated: $\widehat{\mathcal H}_1= \left\{ \bm x\in\mathcal X: \widehat\phi_1^{-}(\bm x)\geq\eta \right\}.$ Participants with profiles in \(\widehat{\mathcal H}_1\) are excluded from subsequent recruitment, defining the harm-excluded population $\mathcal A = \mathcal X\setminus\widehat{\mathcal H}_1.$ To approximate population-level quantities under \(F_X\), we use the fixed reference sample throughout the trial to ensure that subgroup prevalence is estimated relative to the initially eligible population as enrollment criteria change. The proportion of the initial eligible population remaining eligible is estimated by $\widehat\varrho=\frac{1}{N_{\mathrm{ref}}} \sum_{j=1}^{N_{\mathrm{ref}}} \mathbf 1\{\boldsymbol x_j^{\mathrm{ref}}\in\mathcal A\}.$ The design requires that this proportion be at least as large as a prespecified value \(\varrho_{\min}\). If \(\widehat\varrho<\varrho_{\min}\), the trial stops for eligible population futility. Otherwise, the trial proceeds to stage II, and the next cohort is enrolled from \(\mathcal A\). Participants with profiles in \(\widehat{\mathcal H}_1\) who enrolled prior to exclusion are retained for subsequent analyses.

At each of the stage II analyses \(k=2,\ldots,K\), the treatment-sensitive subgroup is estimated within the eligible population, $\widehat{\mathcal S}_k = \left\{ \boldsymbol x\in\mathcal A: \widehat\phi_k^{+}(\boldsymbol x)\geq\eta \right\}.$ Therefore, \(\widehat{\mathcal S}_k \subseteq \mathcal A\) and \(\widehat{\mathcal S}_k \cap \widehat{\mathcal H}_1 = \varnothing\) for all \(k \ge 2\). As \(\widehat{\mathcal S}_k\) is re-estimated over the eligible population \(\mathcal A\) at each analysis, the estimated treatment-sensitive subgroups need not be nested across analyses. At analysis $k$, the proportion of the initially eligible population classified as treatment-sensitive is estimated by $\widehat\rho_k=N_{\mathrm{ref}}^{-1}\sum_{j=1}^{N_{\mathrm{ref}}}\mathbf{1}\{\boldsymbol{x}_j^{\mathrm{ref}}\in\widehat{\mathcal S}_k\}$. Consistent with the minimum subgroup prevalence specified in Section \ref{sec:analysis_model}, the trial stops for subgroup-size futility if \(\widehat\rho_k<\rho_{\min}\). Otherwise, posterior evidence for subgroup-level efficacy and futility in \(\widehat{\mathcal S}_k\) is summarized as:
\[
E_k =
\Pr\!\left\{
{\operatorname{ATE}}_{\widehat{\mathcal S}_k}
>\Delta_{\mathrm{trial},E}
\mid\mathcal O_{n_k}
\right\},
\quad
F_k =
\Pr\!\left\{
{\operatorname{ATE}}_{\widehat{\mathcal S}_k}
<\Delta_{\mathrm{trial},F}
\mid\mathcal O_{n_k}
\right\}.
\]
Here, $\Delta_{\mathrm{trial},E}$ and $\Delta_{\mathrm{trial},F}$ are the prespecified subgroup-level efficacy and futility margins with \(\Delta_{\mathrm{trial},E}\geq\Delta_{\mathrm{trial},F}\). At an interim analysis \(k<K\), the trial stops for efficacy if \(E_k>\gamma_{E,k}\), or for treatment-effect futility if \(F_k>\gamma_{F,k}\). If neither stopping boundary is crossed, the next \(n_{k+1}-n_k\) participants are recruited from \(\widehat S_k\), with eligibility criteria unchanged until the next planned analysis. At the final analysis, treatment benefit is declared in \(\widehat{\mathcal S}_K\) if \(\widehat\rho_K\geq\rho_{\min}\) and \(E_K>\gamma_{E,K}\); otherwise, the trial terminates without an efficacy declaration. Because \(E_k+F_k\leq1\) and the calibrated thresholds satisfy \(\gamma_{E,k}+\gamma_{F,k}\geq1\), the efficacy and futility stopping thresholds will not be crossed simultaneously.

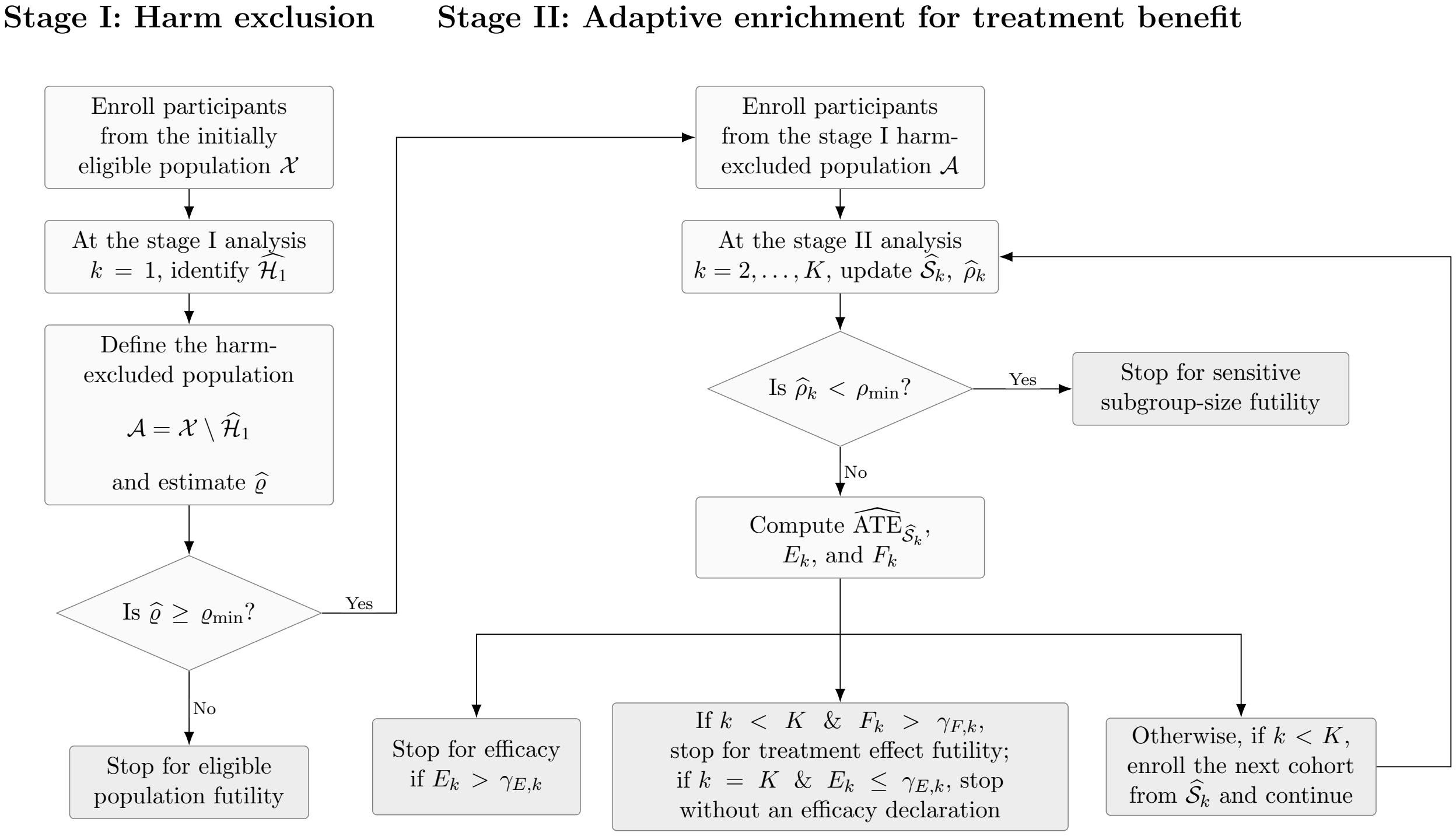
\begin{figure}[!htbp]
\normalsize
\centering

\makebox[\textwidth][c]{%
\resizebox{1.0\textwidth}{!}{
\begin{tikzpicture}

\tikzset{
  process/.style={
    draw=black!50,
    fill=black!2,
    rounded corners=2pt,
    minimum height=0.95cm,
    text width=4.3cm,
    align=center,
    inner sep=5pt,
    font=\small
  },
  action/.style={
    process,
    fill=black!7,
    text width=3.5cm
  },
  stop/.style={
    action
  },
  decision/.style={
    diamond,
    aspect=2.3,
    draw=black!50,
    fill=black!2,
    align=center,
    inner sep=2pt,
    text width=3.0cm,
    font=\small
  },
  stage/.style={
    font=\bfseries\large,
    align=center
  },
  flow/.style={
    -{Latex[length=2.2mm]},
    line width=0.5pt
  },
  branchlabel/.style={
    font=\scriptsize,
    fill=white,
    inner sep=1.5pt
  },
  decisionaction/.style={
   action,
  minimum height=1.55cm,
  align=center,
  inner ysep=4pt,
  font=\small
}
}

\begin{scope}

\node[stage] (stage1title)
  {Stage I: Harm exclusion};

\node[process, below=7mm of stage1title] (enroll1)
  {Enroll participants from the initially eligible population
 \(\mathcal X\)};

\node[process, below=5mm of enroll1] (updateH)
  {At the stage I analysis $k=1$, identify
 \(\widehat{\mathcal H_1}\)};

\node[process, below=5mm of updateH] (defineA)
  {Define the harm-excluded population
   \[
   {\mathcal A}
   =
   \mathcal X
   \setminus
   \widehat{\mathcal H}_1
   \]
   and estimate \(\widehat{\varrho}\)};

\node[decision, below=8mm of defineA] (feasible)
  {Is
   \(\widehat{\varrho}
   \geq\varrho_{\min}\)?};

\node[stop, below=12mm of feasible] (stopStage1)
  {Stop for eligible population futility};

\draw[flow] (enroll1) -- (updateH);
\draw[flow] (updateH) -- (defineA);
\draw[flow] (defineA) -- (feasible);

\draw[flow]
  (feasible.south)
  -- node[branchlabel, right] {No}
  (stopStage1.north);

\end{scope}

\begin{scope}[xshift=10.5cm]

\node[stage] (stage2title)
  {Stage II: Adaptive enrichment for treatment benefit};

\node[process, below=7mm of stage2title] (enroll2)
  {Enroll participants from the stage I harm-excluded population
 \(\mathcal A\)};

\node[process, text width=4.75cm, below=5mm of enroll2] (updateS)
  {At the stage II analysis \(k=2,\ldots,K\), update
   \(  \widehat{\mathcal S}_k, \;\widehat{\rho}_k\)};

\node[decision, below=6mm of updateS] (lowprev)
  {Is
   \(\widehat{\rho}_k
   <\rho_{\min}\)?};

\node[stop, text width=4.1cm, right=16mm of lowprev] (sizefut)
  {Stop for sensitive subgroup-size futility};

\node[process, below=8mm of lowprev] (compute)
  {Compute
   \(\widehat{\mathrm{ATE}}_
   {\widehat{\mathcal S}_k}\),
   \(E_k\), and \(F_k\)};

\node[
  decisionaction,
  text width=7cm,
  below=20mm of compute
] (futdecision)
  {If \(k<K \;\& \; F_k>\gamma_{F,k}\), stop for treatment effect futility; \\
   if \(k=K \;\& \;E_k\le\gamma_{E,k}\), stop without an efficacy declaration};

\node[
  decisionaction,
  text width=3cm,
  left=5mm of futdecision
] (effdecision)
  {Stop for efficacy\\
   if \(E_k>\gamma_{E,k}\)};

\node[
  decisionaction,
  text width=4cm,
  right=6mm of futdecision
] (continue)
  {Otherwise, if \(k<K\),\\
  enroll the next cohort from $\widehat{\mathcal S}_k$
 and continue};

\draw[flow] (enroll2) -- (updateS);
\draw[flow] (updateS) -- (lowprev);

\draw[flow]
  (lowprev.east)
  -- node[branchlabel, above] {Yes}
  (sizefut.west);

\draw[flow]
  (lowprev.south)
  -- node[branchlabel, right] {No}
  (compute.north);

\coordinate (decisionsplit) at
  ($(compute.south)+(0,-9mm)$);

\draw[line width=0.5pt]
  (compute.south)
  -- (decisionsplit);

\draw[flow]
  (decisionsplit)
  -| (effdecision.north);

\draw[flow]
  (decisionsplit)
  -- (futdecision.north);

\draw[flow]
  (decisionsplit)
  -| (continue.north);

\draw[flow]
  (continue.east)
  -- ++(12mm,0)
  |- (updateS.east);

\end{scope}

\coordinate (transition) at
  ($(feasible.east)+(12mm,0)$);

\draw[flow]
  (feasible.east)
  -- node[branchlabel, above] {Yes}
  (transition)
  |- (enroll2.west);

\end{tikzpicture}%
}
}
 \caption{Visualization of the decision rules for the two-stage Bayesian adaptive design.}

\label{fig:workflow}
\end{figure}
\FloatBarrier

Figure~\ref{fig:workflow} summarizes the decision rules for the proposed two-stage Bayesian adaptive design. Stage I performs a single harm-screening analysis and determines whether a sufficiently large eligible population exists. If the trial proceeds, stage II adaptively restricts subsequent enrollment to the current estimated treatment-sensitive subgroup and permits stopping for insufficient treatment-sensitive subgroup size, treatment-effect futility, or efficacy. At the final analysis, the trial either declares efficacy or terminates without an efficacy declaration. The timing of the stage I and stage II analyses should be prespecified at the design stage to balance accumulating sufficient information for reliable subgroup learning and retaining sufficient subsequent enrollment for adaptation. The \textit{two-stage} refers to distinct decision objectives rather than the number of analyses. The framework could be extended to include additional harm-screening or efficacy/futility analyses, with prespecified analysis times and eligibility-update rules and corresponding recalibration of the design.

In practice, the individual-level margin \(\Delta_{\mathrm{ind}}\), the trial-level efficacy and futility margins \(\Delta_{\mathrm{trial},E}\), \(\Delta_{\mathrm{trial},F}\), the minimum eligible-population and treatment-sensitive subgroup proportions \(\varrho_{\min},\rho_{\min}\) are based on clinical and practical considerations rather than treated as free design parameters to be tuned. Conditional on these choices, the subgroup threshold \(\eta\) and posterior stopping thresholds are design parameters, which are calibrated in simulation studies to achieve desired design operating characteristics \citep{berry2010bayesian}.

\FloatBarrier
\section{Simulation Study}
\label{chap:simulation}
We evaluate the empirical operating characteristics of the proposed design across a range of data-generating processes (DGPs) by simulating trials with the adaptive enrichment design described in Section~\ref{chap:METHODS}.  The simulations in this section focus on settings where no subgroup is truly harmed by the treatment. The objective is to focus on the adaptive enrichment component of the design.

For each scenario, we simulated \(B=1000\) trials with a maximum sample size of \(n_K=1000\). The schedule of interim analyses was adapted from existing adaptive enrichment designs. We scheduled the stage I harm-screening analysis at 40\% of the maximum enrollment, drawing on the practical recommendation of \citet{park2022bayesian} to initiate adaptive enrichment after approximately one-third to one-half of the maximum sample size. The stage II benefit-enrichment analysis was scheduled at 60\% of the maximum enrollment, adopting the enrollment fraction used by \citet{maleyeff2024adaptive}, who conducted their interim analysis after 300 of a maximum 500 participants. Our schedule places harm screening before benefit enrichment and, if the trial continues, leaves the final 40\% of enrollment available for recruitment within the estimated treatment-sensitive subgroup. Eligible participants were randomized with equal allocation probability throughout the trial.

\subsection{Simulation scenarios}
We assessed nine simulation scenarios formed by crossing three DGPs with three treatment-effect settings: a global null, a small-subgroup null, and an alternative. Under the global null, treatment had no effect on either endpoint at any covariate profile. Under the small-subgroup null and the alternative, treatment benefited 5\% and 60\% of the initially eligible population with no effect elsewhere. The 5\% subgroup falls below the prespecified minimum of $\rho_{\min}=0.10$, allowing us to assess type I error when a benefit is set to a subgroup of insufficient prevalence. Any profile classified as harmed at stage I was a false positive classification. These scenarios were designed to reflect randomized trials with multiple discrete endpoints and heterogeneous treatment effects. Across all scenarios, we generated five candidate variables: three binary variables denoted \((x_1, x_2, x_3)\) and two continuous variables denoted \((x_4, x_5)\). Variables could be prognostic, prescriptive, both or neither. Prognostic variables affected outcomes regardless of treatment assignment; prescriptive variables modified the treatment effect and defined the treatment-sensitive subgroup. Table~\ref{tab:scenario} reports the sensitive subgroup and its population prevalence, together with the average treatment effects within and outside the subgroup. Holding the subgroup prevalence and primary endpoint subgroup ATE approximately constant across the three alternative DGPs helps comparisons across data generating mechanisms.

\FloatBarrier
\begin{table}[!htbp]
\normalsize
\centering
\caption{Treatment effect settings used in the simulation study}
\label{tab:scenario}
\footnotesize
\setlength{\tabcolsep}{2.5pt}
\renewcommand{\arraystretch}{1.08}
\begin{tabular*}{\linewidth}{@{\extracolsep{\fill}}lccccc@{}}
\toprule
Effect setting & DGP & 	Outcome model structure  & Prevalence  & $\text{ATE}_S$ & $\text{ATE}_{NS}$\\
\midrule
Global null & 	1-3 & 	Corresponding DGP specific structure & 0\% & --  & 0  \\
Small-subgroup null   & 1 & Tree-structured & 5\% & 0.15 & 0 \\
Small-subgroup null   & 2 & Logistic linear regression & 5\% & 0.15 & 0 \\
Small-subgroup null   & 3 & 	Nonlinear & 5\% & 0.15 & 0 \\
Alternative   & 1 & Tree-structured & 60\% & 0.15 & 0 \\
Alternative   & 2 & Logistic linear regression & 60\% & 0.15 & 0 \\
Alternative   & 3 & 	Nonlinear & 60\% & 0.15 & 0 \\
\bottomrule
\end{tabular*}\par
\vspace{3pt}
\begin{minipage}{\linewidth}
\footnotesize
\setlength{\parskip}{2pt}
\textit{Note.} $\mathrm{ATE}_S$ and $\mathrm{ATE}_{NS}$ denote the average treatment effects on the primary endpoint within the sensitive and non-sensitive subgroups, respectively. Under the small-subgroup null, the sensitive subgroup is defined by \(X_4>\Phi^{-1}(0.95)\) in all three DGPs. Under the alternative, it is defined by \(X_4>\Phi^{-1}(0.4)\) in DGPs 1 and 3 and by \(X_3=1\) in DGP 2.\par
\end{minipage}
\end{table}

The null settings allow us to assess type I error control, whereas the alternative settings allow us to assess power and subgroup detection when a true treatment-sensitive subgroup exists. Data were simulated under three DGPs chosen to represent distinct and practically relevant settings for multi-endpoint trials. DGP~1 is a setting aligned with tree-based models, which uses a shared treatment effect structure across the endpoints, with residual endpoint dependence induced by a Gaussian copula. DGP~2 is a parametric setting in which binary outcomes are generated from a generalized linear model with prespecified linear main effects and treatment-by-covariate interactions. Under the alternative, it provides a correctly specified setting for the BHM logistic likelihood and serves as a benchmark for assessing efficiency under linear predictors. DGP~3 combines nonlinear baseline risk with nonlinear treatment effect heterogeneity. The treatment effect varies non-monotonically within the sensitive subgroup. This scenario assesses the sensitivity of parametric approaches to model misspecification. All three DGPs are constructed with \textit{concordant} treatment-effect patterns across endpoints; i.e., under the small-subgroup null and the alternative setting, treatment increases the probabilities of both favorable outcomes within the same subgroup and does not affect either endpoint outside that subgroup. The simulations, therefore, assess performance when the auxiliary endpoint is informative about the primary-endpoint subgroup structure. Web Appendix B reports the parameter settings for each DGP.

In the simulation study, we set $\Delta_{\mathrm{ind}}=\Delta_{\mathrm{trial},E}=\Delta_{\mathrm{trial},F}=0$ to focus on detecting any positive treatment benefit. Other clinically meaningful margins could be considered with recalibration of the design parameters. For stage II, we set the minimum prevalence of the treatment-sensitive subgroup in the initially eligible population to $\rho_{\min}=0.10$, following \citet{park2022bayesian}, who recommend values between 0.01 and 0.10 and use 0.10 in their simulation study. For stage I, we adopt the same numerical threshold, $\varrho_{\min}=0.10$, as a practical safeguard against continuing the trial when harm screening leaves only a very small fraction of the initial population eligible for recruitment.

We compare mBART with two existing approaches for learning treatment effect heterogeneity and deriving individualized treatment recommendations with binary outcomes: (i) a univariate BART model fit to the primary outcome only, representing a flexible single-endpoint approach \citep{chipman2010bart} and (ii) a parametric Bayesian multivariate hierarchical model (BHM), representing a linear parametric benchmark which jointly models the endpoints and borrows information across them \citep{wu2024bayesian}. These comparators allow us to assess mBART against a flexible model using only the primary endpoint and a parametric model with cross-endpoint borrowing. Detailed specifications and computational settings for the comparator models are provided in Web Appendix C.

We consider a range for the individual-level posterior classification thresholds, \(\eta\in\{0.60,\) \(0.65,\ldots,0.90\}\), which is used for both stage I harm screening and stage II treatment-sensitive enrichment. The efficacy thresholds are calibrated for mBART using \(B=1000\) simulated trials under each of the three global null scenarios. We iteratively adjust the efficacy thresholds and evaluate empirical overall type I error across the candidate values of \(\eta\), using the maximum rate across the global null scenarios as the calibration summary. The selected thresholds, \(\gamma_E=(0.995,0.990)\), yield empirical type I error rates generally close to or below the nominal level of 0.05 over the range of \(\eta\). Closeness to the nominal level is assessed using the nominal-reference Monte Carlo tolerance $(0.05 \pm 1.96\sqrt{0.05(1-0.05)/B})$. The interim treatment-effect futility threshold was fixed at \(\gamma_F=0.80\). We then applied the same thresholds without recalibration to assess type I error under the small-subgroup null and power under the alternative. For the main comparisons, the same decision rules are applied to BART and BHM. These comparisons assess different outcome models within the same adaptive enrichment design.

For each scenario and method, we evaluate the operating characteristics of the adaptive design. Under both null scenarios, the probability of declaring efficacy at any stage is the overall type I error rate, while under the alternative scenarios, it is power. For each scenario, we drew a fixed reference sample of $N_{\mathrm{ref}}=5000$ baseline profiles from the initially eligible population. We used these profiles to estimate subgroup prevalence, subgroup treatment effects, and to evaluate subgroup detection at trial termination. Subgroup detection is summarized by accuracy, precision, sensitivity, specificity, balanced accuracy, and the F1 score. The F1 score is the harmonic mean of precision and sensitivity, reflecting both how many selected participants truly belong to the treatment-sensitive subgroup and how many members of the true sensitive subgroup are selected. Subgroup discrimination is summarized by the area under the receiver operating characteristic curve (AUC). For the estimated subgroup ATE, we report the overall bias relative to the true ATE in the true treatment-sensitive subgroup. This overall bias is further decomposed into estimation bias within the selected subgroup and subgroup-selection bias. We also evaluate generalized power (GP), defined as the probability that a simulated trial both declares efficacy and achieves a prespecified level of subgroup detection. We consider two detection requirements: balanced accuracy greater than 0.60 and an F1 score greater than 0.75, yielding \(\mathrm{GP_\mathrm{BA}}\) and \(\mathrm{GP}_{F1}\), respectively. The two detection criteria emphasize different aspects of classification. With a treatment-sensitive subgroup prevalence of approximately 0.60, an all-positive rule has a population F1 score of 0.75. The F1-based criterion therefore emphasizes detection of sensitive participants, whereas the balanced-accuracy criterion additionally requires discrimination beyond this baseline. Formal definitions and Monte Carlo estimators are provided in Web Appendix D.

\FloatBarrier
\subsection{Simulation Results}
\label{chap:RESULTS}

\begin{figure}[!htbp]
\normalsize
  \centering
  \includegraphics[width=.94\linewidth]{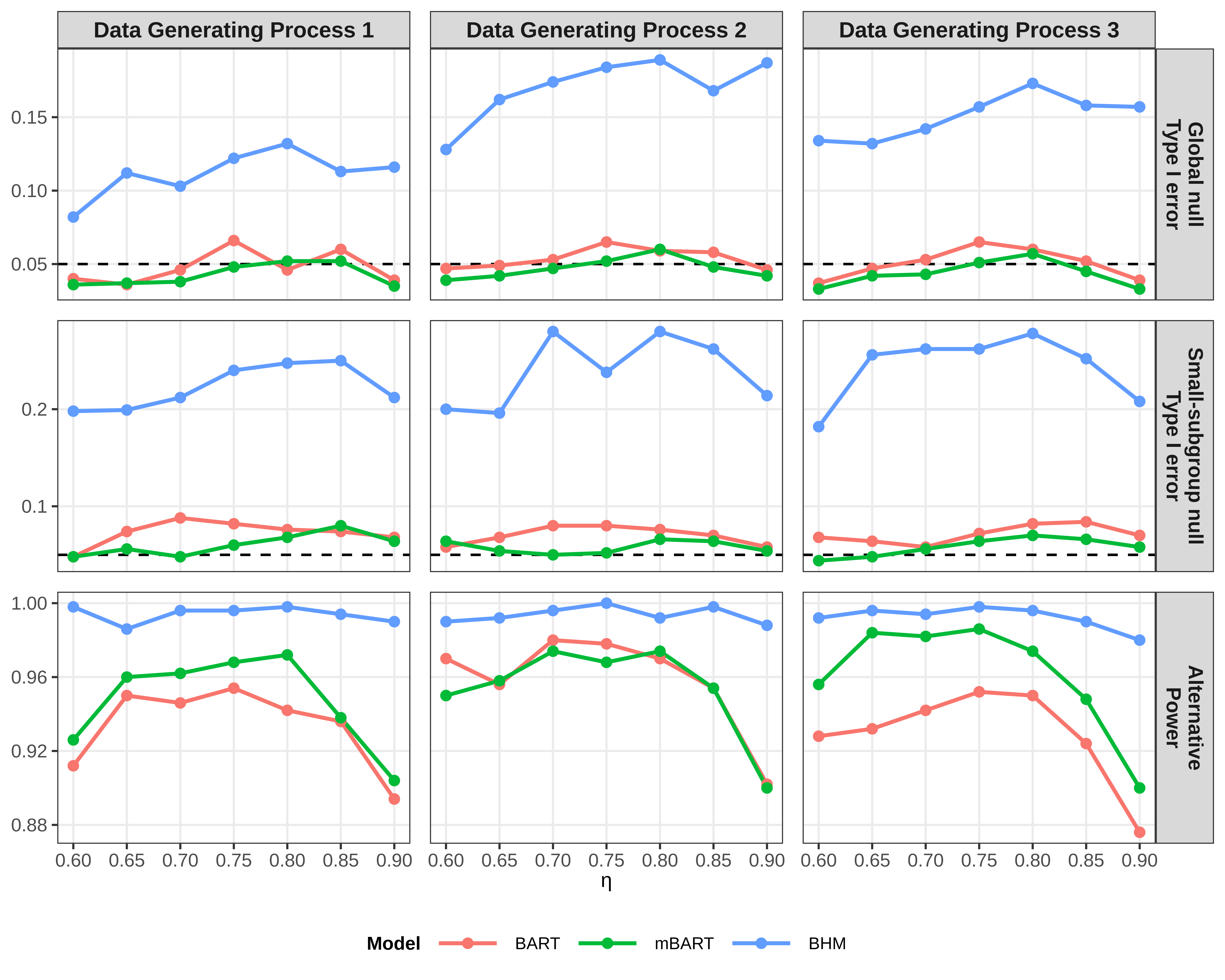}
  \caption{Empirical overall type I error under the global null (upper panels), the small-subgroup null (middle panels) and power (lower panels) for BART, mBART, and BHM across three DGPs, plotted against subgroup-classification threshold $\eta$. All methods use the same efficacy thresholds $\gamma_{E}$ = (0.995, 0.990) calibrated under mBART. Dashed horizontal lines indicate the nominal type I error level of 0.05.}
    \label{fig:typeI_power}
\end{figure}

Figure~\ref{fig:typeI_power} summarizes empirical overall type I error and power for mBART, BART, and BHM across DGPs against the subgroup-selection threshold \(\eta\). The upper and middle panels show overall type I error under the global and the small-subgroup null, respectively, and the lower panels show power under the corresponding alternatives. For all methods, we use efficacy thresholds of \(\gamma_E=(0.995,0.990)\) at the stage II interim and final analyses, respectively, calibrated under mBART. Across the global null scenarios, empirical type~I error rates for BART and mBART are generally close to or below the nominal level of $0.05$, whereas BHM shows substantial type I error inflation across all null scenarios. Under the small-subgroup null, mBART and BART showed slight inflation in some settings with empirical type I error rates ranging from 0.044 to 0.080 and from 0.048 to 0.088, respectively. For BHM, the corresponding rates ranged from 0.182 to 0.280. Separate BHM calibration uses more stringent efficacy thresholds \(\gamma_E=(0.999,0.998)\) to bring empirical type I error close to the nominal level under the global null. Thus, BHM requires stricter posterior evidence for efficacy declaration than mBART and BART to control the error rate.

Under the alternative scenarios, mBART achieves higher power than BART in DGPs~1 and~3, whereas the two methods perform similarly in DGP~2. For both methods, power is highest at intermediate values of $\eta$ and declines at more stringent thresholds.  This pattern is consistent with stronger enrichment for treatment benefit at moderate thresholds, followed by a reduction in subgroup size that can make the minimum subgroup prevalence requirement \(\widehat{\rho}_k\geq\rho_{\min}\) harder to satisfy. BHM achieves near-maximal power across the alternative scenarios, accompanied by inflated type I error under the null scenarios. We use \(\eta=0.80\) as an illustrative operating point with relatively high power across the evaluated scenarios. Additional subgroup detection results across the $\eta$ grid are reported in Web Appendix E.1.

\FloatBarrier
\begin{table}[!htbp]
\normalsize
\centering
\footnotesize
\captionsetup{justification=centering,width=.92\linewidth}
\caption{Operating characteristics under the alternative scenarios at $\eta=0.8$ using the same efficacy thresholds}
\label{tab:simu_compare}

\setlength{\tabcolsep}{2.5pt}
\renewcommand{\arraystretch}{1.08}
\begin{tabular*}{\linewidth}{@{\extracolsep{\fill}}l*{9}{c}@{}}
\toprule
& \multicolumn{3}{c}{\scalebox{.87}{\textbf{Data Generating Process 1}}}
& \multicolumn{3}{c}{\scalebox{.87}{\textbf{Data Generating Process 2}}}
& \multicolumn{3}{c}{\scalebox{.87}{\textbf{Data Generating Process 3}}} \\
\cmidrule(lr){2-4}
\cmidrule(lr){5-7}
\cmidrule(lr){8-10}
& BART & mBART & BHM
& BART & mBART & BHM
& BART & mBART & BHM \\
\midrule

$^{a}$harm screening \%
& 1\%  & 1\% & 6\%
& 3\%  & 2\% & 9\%
& 1\%  & 1\% & 7\%\\

Accuracy
& 0.67 & 0.70 & 0.73
& 0.82 & 0.81 & 0.83
& 0.68 & 0.72 & 0.75 \\

Precision
& 0.73 & 0.74 & 0.80
& 0.85 & 0.83 & 0.88
& 0.75 & 0.77 & 0.81 \\

Sensitivity
& 0.79 & 0.83 & 0.77
& 0.91 & 0.91 & 0.83
& 0.79 & 0.83 & 0.79 \\

Specificity
& 0.47 & 0.48 & 0.67
& 0.69 & 0.67 & 0.82
& 0.51 & 0.53 & 0.69 \\

F1 Score
&0.73 &0.76 &0.77
 &0.86 &0.85 &0.84
 &0.74 &0.77 &0.78\\

$^{b}\mathrm{ATE}_{\widehat S}$ bias
& -0.029 & -0.032 &  0.008
& -0.018 & -0.022 &  0.010
& -0.027 & -0.030 &  0.009 \\

Estimation bias
& 0.012 & 0.008 & 0.038
& 0.005 & 0.002 & 0.027
& 0.010 & 0.002 & 0.035 \\

Selection bias
& -0.042 & -0.039 & -0.030
& -0.023 & -0.024 & -0.017
& -0.037 & -0.032 & -0.026 \\

AUC
& 0.76 & 0.81 & 0.82
& 0.93 & 0.93 & 0.91
& 0.78 & 0.83 & 0.84 \\

$\mathrm{GP}_{F1}$
& 0.60 & 0.73 & 0.66
& 0.84 & 0.83 & 0.81
& 0.64 & 0.78 & 0.73 \\

$\mathrm{GP}_{\mathrm{BA}}$
& 0.49 & 0.63 & 0.88
& 0.81 & 0.80 & 0.93
& 0.59 & 0.73 & 0.90 \\

$^{c}\mathrm{ESS}$
& 746 & 742 & 632
& 731 & 742 & 646
& 754 & 736 & 628 \\

$^{d}\mathrm{RMSE}$
& 0.053 & 0.052 & 0.049
& 0.051 & 0.050 & 0.053
& 0.051 & 0.051 & 0.049 \\

$^{e}$Enrichment \%
& 77\% & 82\% & 83\%
& 93\% & 91\% & 93\%
& 79\% & 84\% & 84\% \\

Runtime (min)
& 16 & 61 & 88
& 17 & 60 & 95
& 16 & 59 & 85\\
\bottomrule
\end{tabular*}\par
\vspace{3pt}
\begin{minipage}{\linewidth}
\footnotesize
\setlength{\parskip}{2pt}
$^{a}$False harm screening rate is the proportion of individuals classified by the stage I selection rule as harmed by treatment.\par
$^{b}\mathrm{ATE}_{\widehat S}$ bias compares the posterior mean ATE in the
model-selected subgroup with the true ATE in the true treatment sensitive
subgroup. Web Appendix E.2 decomposes this quantity
into estimation and subgroup selection bias components.\par
$^{c}\mathrm{ESS}$ denotes the expected number of randomized participants
enrolled at trial termination.\par
$^{d}\mathrm{RMSE}$ is the posterior-draw root mean square error of the estimated subgroup average treatment effect.\par
$^{e}$Enrichment \% is the proportion of truly treatment sensitive
participants in the final recruited cohort among trials that reach this stage.\par
\end{minipage}
\end{table}

Table~\ref{tab:simu_compare}  summarizes the performance at $\eta=0.8$ under $\gamma_E=(0.995,0.990)$. Because none of the scenarios contains a truly harmed subgroup, the false harm-screening rate quantifies the proportion of profiles incorrectly classified as harmed by the treatment at stage I. Across these scenarios, the mean rates are approximately 1\%--3\% for BART and mBART, compared with 6\%--9\% for BHM. At stage II, mBART improves sensitivity and AUC relative to BART in both DGPs 1 and 3. The corresponding improvements in \(\mathrm{GP}_{F1}\) are 13 and 14 percentage points, respectively, while \(\mathrm{GP}_{BA}\) increases by 14 percentage points in both scenarios. Differences between the two methods are small and mixed in DGP 2. Among trials that reach the final recruitment cohort, the proportion of truly sensitive participants is 5 percentage points higher with mBART than with BART in both DGPs 1 and 3. Relative to BHM, mBART has higher sensitivity in all three DGPs, while BHM has higher accuracy, precision, and specificity. F1-based generalized power is higher for mBART in all three DGPs, whereas generalized power based on balanced accuracy is higher for BHM. BHM also has the smallest expected sample size in each DGP. These trial-level comparisons should be interpreted alongside BHM's elevated type~I error under the same efficacy thresholds.

Web Appendix E.2 separately assesses estimation error within the selected subgroup and discrepancies between the selected and true treatment-sensitive subgroups. Subgroup ATE bias and RMSE are calculated among trials that do not stop for futility. Although BHM has an overall bias closer to zero, this reflects partial cancellation between positive estimation bias and negative subgroup selection bias. Across the three DGPs, mBART has estimation bias closer to zero than BHM.  These results indicate different sources of error in the subgroup ATE across methods; a smaller overall bias alone does not establish more accurate estimation within the selected subgroup. Overall, RMSE was similar across methods, ranging from 0.049 to 0.053 across the three DGPs. Expected sample size is slightly smaller for mBART than for BART in DGPs~1 and~3 and slightly larger in DGP~2. Across the three DGPs, mBART requires 3-4 times the computation time of BART but less time than BHM. These timings reflect the implemented adaptive simulation procedures, including their stopping behavior, rather than a comparison of fitting time at a fixed sample size.

Across the scenarios considered  under the same efficacy thresholds, BHM has higher power and smaller expected sample size accompanied by inflated type I error. The supplementary analysis in Web Appendix E.3 evaluates BHM using the more stringent efficacy thresholds $\gamma_E=(0.999,0.998)$. At $\eta=0.80$, empirical type I error rates are 0.030, 0.060, and 0.043 under the global null DGPs 1--3, respectively, while power remains high at 0.980, 0.974, and 0.976 under the corresponding alternatives. BHM still shows smaller expected sample sizes than mBART (Web Table 2). Consistent with the main analysis, mBART has higher subgroup sensitivity in all three DGPs and higher F1-based generalized power in DGPs 1 and 3; F1-based generalized power is similar in DGP 2. BHM has higher specificity in all three DGPs.

\FloatBarrier
\section{Trial-informed HIV vaccine simulation with a harmed subgroup}
\label{chap:application}

Motivated by the HVTN 502/Step and HVTN 503/Phambili trials, we further evaluate the proposed two-stage design in a synthetic scenario in which a particular subgroup is harmed by the intervention. As described earlier, neither trial demonstrated preventive efficacy of the MRKAd5 vaccine. In the HVTN 502/Step trial, follow-up analyses suggested increased HIV-1 acquisition among vaccinated men who were Ad5 seropositive or uncircumcised \citep{buchbinder2008efficacy,duerr2012extended}. This was not observed in the HVTN 503/Phambili trial, although extended follow-up supported increased HIV-1 acquisition among men assigned to the vaccine arm \citep{moodie2015continued}. Together, these findings provide a clinically motivated setting for evaluating subgroups with elevated vaccine-associated risk. The analysis is a methodological illustration based on synthetic data. It does not reproduce either trial and does not use participant-level data from either study.

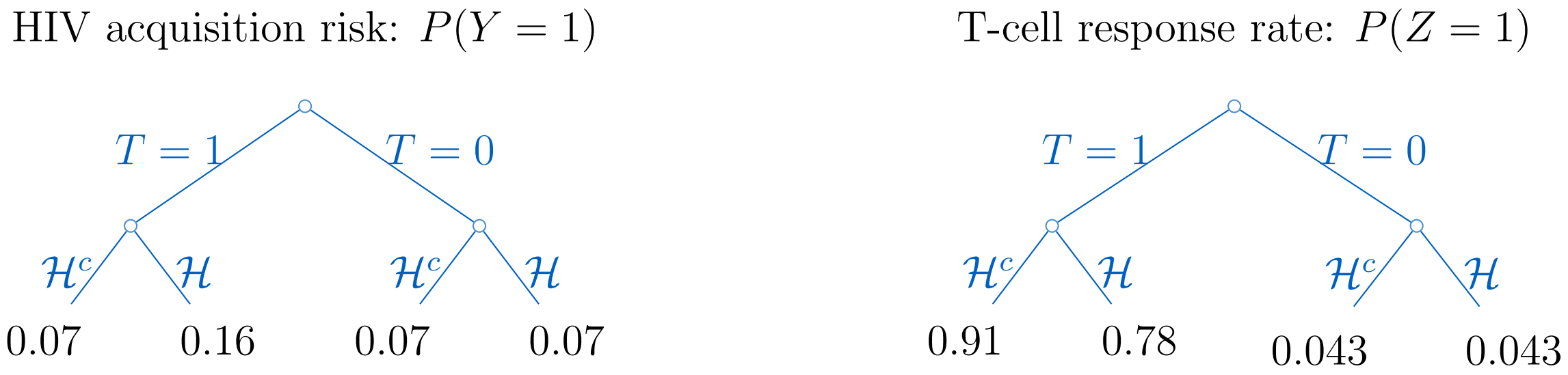
\begin{figure}[!htbp]
\normalsize
\centering
\begin{minipage}[t]{0.45\textwidth}
\centering
\[\text{HIV acquisition risk: } P(Y=1)\]
\begin{forest} my tree
  [ {}, name=root
    [ {}, edge label={node[pos=0.35, xshift= 7mm, myblue]{\(\,T=0\,\)}}
      [ {\(0.07\)}, edge label={node[pos=0.55, xshift= 8pt,myblue]{\(\mathcal H\)}} ]
      [ {\(0.07\)}, edge label={node[pos=0.55, xshift=-8pt, myblue]{\(\mathcal H^c\)}} ]
    ]
    [ {}, edge label={node[pos=0.35, xshift= -7mm, myblue]{\(\,T=1\,\)}}
      [ {\(0.16\)}, edge label={node[pos=0.55, xshift= 8pt,myblue]{\(\mathcal H\)}} ]
      [ {\(0.07\)}, edge label={node[pos=0.55, xshift= -8pt,myblue]{\(\mathcal H^c\)}} ]
      ]
  ]
\end{forest}

\end{minipage}
 \hfill
\begin{minipage}[t]{0.45\textwidth}

\centering
\[\text{T-cell response rate: } P(Z=1)\]
\begin{forest} my tree
  [ {}, name=root
    [ {}, edge label={node[pos=0.35, xshift= 7mm, myblue]{\(\,T=0\,\)}}
      [ {\(0.043\)}, edge label={node[pos=0.55, xshift= 8pt,myblue]{\(\mathcal H\)}} ]
      [ {\(0.043\)}, edge label={node[pos=0.55, xshift= -8pt,myblue]{\(\mathcal H^c\)}} ]
    ]
    [ {}, edge label={node[pos=0.35, xshift=-7mm, myblue]{\(\,T=1\,\)}}
      [ {\(0.78\)}, edge label={node[pos=0.55, xshift= 8pt,myblue]{\(\mathcal H\)}} ]
      [ {\(0.91\)}, edge label={node[pos=0.55, xshift= -8pt,myblue]{\(\mathcal H^c\)}} ]
   ]
  ]
\end{forest}

\end{minipage}
\captionsetup{justification=centering}
\caption{Synthetic conditional probabilities of HIV acquisition and T-cell response by treatment arm and the assumed harmed subgroup with
\(\mathcal H=\{\text{uncircumcised, Ad5 seropositive males}\}\).}

\label{fig:scenario_harm}
\end{figure}

Trial publications from the HVTN 503/Phambili and HVTN 502/Step studies noted several baseline characteristics relevant to HIV-1 acquisition, including age, sex, baseline Ad5 antibody titer, herpes simplex virus type 2 serostatus, and male circumcision status. We used these variables to construct the synthetic population. Vaccine harm was imposed as part of the DGP and should not be interpreted as a finding from either trial. Motivated by previous findings, we constructed $\mathcal H=\{\text{uncircumcised Ad5 seropositive men}\}$ as the assumed harmed subgroup. For the synthetic application, let $Y$ denote HIV status at the end of follow-up, with $Y = 1$ for participants who acquire HIV. Let \(Z\) denote a binary indicator of vaccine-induced T-cell response. To evaluate subgroup detection under a clinically motivated scenario involving treatment harm, we embed the harmed subgroup in this synthetic population. The subgroup is generated through a tree-structured partition of the baseline covariates. Conditional outcome probabilities are chosen to satisfy two objectives. First, individuals in the harmed subgroup have a larger increase in the risk of acquiring HIV under vaccination than participants outside the subgroup. Second, after averaging over the entire synthetic population, the resulting marginal probabilities of HIV acquisition and T-cell response are broadly consistent with those reported in the motivating HIV vaccine studies. We fixed the increase in HIV acquisition risk within the harmed subgroup and used the published marginal rates as approximate targets. Figure~\ref{fig:scenario_harm} illustrates the resulting tree-structured data-generating process. Details of covariate data generation, marginal calibration targets, and efficacy-boundary calibration are provided in Web Appendix F.

The favorable primary outcome is remaining HIV-negative (\(y^*=0\)); a negative ITE therefore indicates increased HIV acquisition risk under vaccination. The true ITE is negative within \(\mathcal H\) and zero outside \(\mathcal H\), with \(\mathrm{ATE}_{\mathcal H}=-0.09\) and \(\mathrm{ATE}_{\mathcal H^c}=0\). Thus, no subgroup benefits from vaccination in this scenario. This setting allows us to evaluate whether stage I harm screening identifies and excludes the harmed subgroup and whether subsequent stage II benefit enrichment appropriately stops for futility when no sensitive subgroup is present.

All trial-level decisions in the HIV application are defined with respect to the clinical endpoint \(Y\); the auxiliary immunogenicity endpoint \(Z\) contributes through the joint outcome model. We use the same adaptive design and analysis methods described in Section \ref{chap:simulation}, with a larger maximum sample size and efficacy-monitoring thresholds calibrated for the application. Because the harmed subgroup represented approximately \(30.8\%\) of the synthetic population and HIV acquisition was relatively uncommon, a larger maximum sample size was used to provide sufficient information for identification of the harmed subgroup. The stage I analysis is conducted at \(n=2000\), the stage II interim analysis at \(n=3000\), and the final analysis at \(n=5000\), preserving the same \(40\%\) and \(60\%\) analysis fractions used in Section~\ref{chap:simulation}. Efficacy thresholds are calibrated for all methods under the same global null configuration with no treatment effect on either HIV status or T-cell response. Calibration details are provided in Web Appendix F.

We evaluate two aspects of performance. First, harmed subgroup detection at stage I is assessed by comparing \(\widehat{\mathcal H}\) with the true harmed subgroup \(\mathcal H\). Using the same definitions as in Web Appendix D, we report accuracy, sensitivity, specificity and AUC. Second, we evaluate the subsequent decision procedure after stage I harm screening. We record the probabilities of stopping for eligible-population futility, subgroup-size futility, declaring efficacy, and completing the final analysis without an efficacy declaration.

\FloatBarrier
\begin{table}[!htbp]
\normalsize
\centering
\footnotesize
\captionsetup{justification=centering,width=.92\linewidth}
\caption{Harmed-subgroup detection and trial termination in the
trial-informed HIV vaccine simulation}
\label{tab:hiv_harm}

\renewcommand{\arraystretch}{1.12}
\begin{tabular}{@{}p{0.4\linewidth}@{}c@{}c@{}c@{}}
\toprule
Performance measure
  & \makebox[0.20\linewidth]{BART}
  & \makebox[0.20\linewidth]{mBART}
  & \makebox[0.20\linewidth]{BHM} \\
\midrule
\multicolumn{4}{@{}l@{}}{\textbf{A. Stage I harmed-subgroup detection}} \\
Accuracy    & 0.74 & 0.84 & 0.84 \\
Sensitivity & 0.79 & 0.96 & 0.97 \\
Specificity & 0.73 & 0.79 & 0.77 \\
AUC         & 0.88 & 0.97 & 0.97 \\
\addlinespace
\multicolumn{4}{@{}l@{}}{\textbf{B. Trial termination reason}} \\
Eligible population futility &  1.4\% &  0.0\% &  0.2\% \\
Interim subgroup-size futility  & 58.0\% & 69.4\% & 45.8\% \\
Final without efficacy       & 33.8\% & 25.2\% & 49.0\% \\
Efficacy                     &  6.8\% &  5.4\% &  5.0\% \\
\midrule
Computing time (min) & 35 & 111 & 818 \\
\bottomrule
\addlinespace[4pt]
\multicolumn{4}{@{}p{1.0\linewidth}@{}}{%
  \fontsize{9}{11}\selectfont\raggedright
  \textit{Note.} All methods used $\eta=0.8 $. Trial termination reason percentages use all simulated trials for each method as the denominator, and the categories are mutually exclusive. \emph{Eligible population futility} occurs at the stage I analysis when the
estimated eligible population after harm exclusion fails the
minimum-size requirement.
\emph{Interim subgroup-size futility} occurs at the stage II interim analysis when the estimated treatment sensitive subgroup
fails to meet the minimum-size requirement.
\emph{Final without efficacy} includes all trials that reach the final analysis without declaring efficacy, whether the estimated subgroup is too small or the efficacy boundary is not crossed.
\emph{Efficacy} denotes an efficacy declaration at the stage II
interim or final analysis. Because no subgroup benefits
in this scenario, the efficacy declaration rate estimates the overall type I error rate. \par
} \\
\end{tabular}
\end{table}
\FloatBarrier

At the stage I analysis, mBART identified 96\% of truly harmed profiles, compared with 79\% for BART and 97\% for BHM (Table~\ref{tab:hiv_harm}, panel A). Since no participant subgroup truly benefits from the intervention, the probabilities of declaring efficacy represent false positive rates, ranging from 0.050 to 0.068. Table~\ref{tab:hiv_harm}, panel B, reports the distribution of trial termination reasons. Subgroup size futility is the most frequent reason for termination for BART and mBART. Meanwhile, BHM most frequently reaches the final analysis without declaring efficacy. Computationally, mBART requires more time than BART, but this additional cost is accompanied by substantially improved harmed subgroup detection. Compared with BHM, mBART required less computing time and had higher specificity. Both methods had an accuracy of 0.84 and an AUC of 0.97. The results illustrate the use of the proposed design for identifying participants at elevated risk of intervention-related harm. The proposed model, mBART, improves harmed subgroup detection relative to the primary-only BART analysis. The reported false efficacy declaration rates apply to the evaluated configuration and selected efficacy thresholds.

\FloatBarrier
\section{Discussion}
\label{chap:discussion}

In this work, we proposed a two-stage Bayesian adaptive enrichment design that uses multiple discrete endpoints to estimate individualized treatment benefit and harm on a prespecified primary endpoint. The design combines joint outcome modeling with initial harm screening, subsequent enrichment for benefit, and efficacy or futility stopping criteria. Subgroups are defined and inferred according to baseline covariates. Auxiliary endpoints contribute to treatment effect estimation, while the primary endpoint remains the target for decision making and drawing conclusions. The design allows evidence of harmful and beneficial intervention effects to inform various decisions at different stages of recruitment and trial.

Both BART and mBART use regression trees to accommodate nonlinearities and interactions. mBART models the joint endpoint profile and derives primary-endpoint treatment effects from its marginal probabilities. Auxiliary information enters through the outcome representation. In the evaluated scenarios with concordant treatment-effect patterns, mBART generally improved subgroup detection and discrimination relative to BART, with the clearest gains in the tree-structured and nonlinear scenarios. The BHM comparator, on the other hand, uses a different mechanism for incorporating auxiliary information. It specifies outcome-specific regressions and shares information through hierarchical priors on direction-aligned treatment-effect coefficients. Under the same efficacy thresholds, BHM's higher power and smaller expected sample size were accompanied by elevated type I error. With BHM-specific efficacy thresholds, mBART retained higher subgroup sensitivity in all three DGPs and higher F1-based generalized power in nonlinear scenarios. The relative performance of these methods consequently depends on whether the priority is subgroup sensitivity, discrimination, power, or sample size.

Several conditions are important for implementation. Our simulations assumed that both outcomes were observed for enrolled participants at each analysis. Delayed outcomes and measurements restricted to a subset of participants would require further extensions or generalizations of our proposed design. Larger sample sizes may also be needed when the primary outcome is uncommon or the subgroup of interest has low prevalence, as in the simulations within the context of the HIV vaccine. Computationally, mBART required more time than BART but substantially less than BHM in that application. Trial planning should account for the time needed to collect interim data and apply the updated recruitment rule. The initial harm-screening rule also has consequences that require careful assessment. Profiles incorrectly classified as harmed in stage I cannot become eligible again as additional data accrue. In populations containing both sensitive and harmed subgroups, early false exclusions could remove individuals who would benefit from treatment. The interim timing and threshold for harm exclusion should therefore balance the detection of harmed profiles against the loss of potentially sensitive profiles. Separate thresholds for harm exclusion and benefit enrichment could be investigated further, given the different consequences of false harm and benefit classifications at the two stages.

Other limitations concern the endpoint types and simulation configurations examined. The scenarios with beneficial treatment effects used concordant treatment effect patterns, so they may not establish gains when auxiliary information is weak or conflicts with the primary endpoint. Alternative orderings of the joint categories were not evaluated, although they may affect posterior inference through the priors assigned to the sequential components. Under the small-subgroup null, the estimated subgroup may include enough individuals with no treatment benefit to meet the minimum prevalence requirement while retaining a positive average effect. This could contribute to the inflated type I error rates. Calibration under the three global null scenarios does not establish type I error control over the entire null hypothesis. The current implementation was evaluated with two discrete endpoints; continuous, longitudinal, and time-to-event outcomes would require extensions.

Advancing precision medicine requires clinical trial designs that can identify both individuals who may benefit from treatment and those who may be harmed, particularly when the underlying patterns of treatment effect heterogeneity are unknown. By leveraging information from auxiliary endpoints, our proposed design has the potential to improve the identification of these subgroups and guide more targeted enrollment in randomized trials.
\section*{Acknowledgments}

This research was supported by a doctoral scholarship from the Fonds de recherche du Qu\'ebec -- Nature et technologies (FRQNT). Shirin Golchi acknowledges support from the Natural Sciences and Engineering Research Council of Canada (NSERC) and FRQNT. Erica E. M. Moodie is a Canada Research Chair (Tier 1) in Statistical Methods for Precision Medicine. The authors acknowledge the use of computing resources provided by the Digital Research Alliance of Canada.

\section*{Conflict of Interest}

The authors have no conflicts of interest to declare.

\section*{Code Availability}
The R code to implement the proposed methods can be found at \url{https://github.com/99jane/mBART_two_stage}.

\bibliographystyle{abbrvnat}
\bibliography{biomlatex/mybib}

\end{document}